\documentclass[aps,prd,reprint,amsmath,amssymb,nofootinbib,nobibnotes,superscriptaddress]{revtex4-2}
\usepackage[utf8]{inputenc}
\usepackage[T1]{fontenc}
\usepackage{amsfonts,mathtools,bm}
\usepackage{booktabs,array}
\usepackage{tikz}
\usepackage[hidelinks]{hyperref}
\newcommand{\GM}{\mathrm{GM}}
\newcommand{\OO}{\mathcal O}
\newcommand{\Tr}{\operatorname{Tr}}

\newcommand{\ket}[1]{\lvert #1\rangle}
\newcommand{\bra}[1]{\langle #1\rvert}

\begin{document}
\title{Independent $\mathtt{q}$-party information and the closed-walk structure \\of genuine multi-entropy in spin models}
\author{Norihiro Iizuka}
\affiliation{Department of Physics, National Tsing Hua University, Hsinchu 300044, Taiwan}
\affiliation{Yukawa Institute for Theoretical Physics, Kyoto University, Kyoto 606-8502, Japan}
\begin{abstract}
In simple spin models, we study what information genuine multi-entropy (GM) captures beyond lower-party measures and which physical processes generate it. First, for every $q\ge3$, we construct two $q$-qubit states that are locally unitarily equivalent under every proper grouping of the parties, yet are distinguished by both $q$-party multi-entropy and GM at every integer replica index $n\ge2$. Both states belong to the ground-state multiplet of the ferromagnetic Heisenberg chain and can be arbitrarily close to a product state. Second, for spin systems near a polarized product state with interactions odd under local parity at both endpoints, we show that only closed walks visiting every party can contribute to GM. In the transverse-field Ising model at $n=2$, the Gaussian spin-wave approximation exactly reproduces the contribution to GM from a single traversal of any simple cycle. On a square, the hard-core constraint first violates the Gaussian identity $\mathrm{GM}_2^{(4)}(1/12)=0$ at sixth order.
\end{abstract}
\maketitle

\section{Introduction}

Multi-entropy extends the replica construction of R\'enyi entropy
from bipartite to multipartite systems~\cite{Gadde:2022cqi,Penington:2022dhr}.
Since $\mathtt{q}$-party multi-entropy also contains contributions
from entanglement involving fewer than $\mathtt{q}$ parties,
genuine multi-entropy (GM) was introduced to isolate the genuinely
$\mathtt{q}$-partite contribution by subtracting lower-party
contributions~\cite{Iizuka:2025ioc,Iizuka:2025caq}.
A fundamental question is whether the replica contraction underlying
$\mathtt{q}$-party genuine multi-entropy provides information about multipartite
entanglement that cannot be extracted from multi-entropies involving
fewer parties.

The answer is not obvious.
Indeed, at $n=2$, the following ``collapse'' has been proved for
pure bosonic Gaussian states and is conjectured for general
qubit stabilizer states: the four-party
multi-entropy is simply one quarter of the sum of the seven
bipartite R\'enyi entropies~\cite{Iizuka:2025pqq, Akella:2026rbe, Chang:2026uds, Camargo:2026mtd}.
Since the tripartite multi-entropies are likewise determined by
bipartite entropies, this collapse implies that the four-party
GM reduces to a linear
combination of bipartite R\'enyi entropies,
\begin{equation}
\label{eq:reconstruction1}
 \GM_2^{(4)}(a)=\left(\frac{1}{12}-a\right)I_3^{(2)},
\end{equation}
where $I_3^{(2)}$ is the R\'enyi-2 tripartite information.
A nonzero $I_3^{(2)}$ can itself certify genuine four-party
entanglement, even though it is constructed entirely from
bipartite entropies \cite{Balasubramanian:2014hda}.
Thus, detecting genuine multipartite entanglement and accessing
information that cannot be reconstructed from lower-party
entropies are logically distinct issues.

This observation motivates two questions.
First, can the four-party multi-entropy distinguish two pure
states that are locally unitarily equivalent with respect to
\emph{every} bipartition and tripartition of the four parties?
Second, which microscopic processes first violate the Gaussian
identity $\GM_2^{(4)}(1/12)=0$ in spin systems near a polarized
product state?

For states satisfying Eq.~\eqref{eq:reconstruction1},
the answer to the first question is obviously no.
A violation of this formula alone, however, does not establish
an affirmative answer, since a different, possibly nonlinear,
function of the lower-party entropies or other local-unitary
invariants might still determine the four-party multi-entropy. For three parties, a family of pure three-qubit states for which $\GM_2^{(3)}$ varies while all bipartite entanglement spectra remain fixed was constructed in Ref.~\cite{Anegawa:2026yee}. By the Schmidt decomposition, any two states in this family are locally unitarily equivalent with respect to every bipartition. For four parties, however, we require local-unitary equivalence not only for every bipartition but also for every tripartition.

In Sec.~\ref{sec:matched}, we answer the first question in the affirmative.
We construct two four-qubit states that are locally unitarily
equivalent with respect to each of the seven bipartitions and
six tripartitions.
Consequently, \emph{all} local-unitary invariants associated
with these thirteen groupings agree.
Nevertheless, their four-party multi-entropies differ at
\emph{every} integer replica index $n\ge2$.
The same difference survives in four-party GM for every value
of the subtraction parameter $a$.
Our construction extends to every $\mathtt{q}\ge3$ and works
even arbitrarily close to a product state.
Both states belong to the same ground-state multiplet
of the ferromagnetic Heisenberg chain. 
In particular, for $\mathtt{q}=4$ and $n=2$, the two Heisenberg ground states are distinguished by $\GM_2^{(4)}(1/12)$, a quantity that vanishes identically for pure bosonic Gaussian states.

For the second question, we turn to the transverse-field Ising model, whose ground state is unique for sufficiently strong fields. We represent the spin model by a graph, with a vertex for each spin
site and a bond between two vertices if the corresponding spins
interact. In the perturbative expansion, the power of each coupling in
a given monomial indicates how many times the corresponding bond is
used.
In Sec.~\ref{sec:walks}, we combine the linked-cluster
expansion~\cite{Singh:2012kjq,Kallin:2013xuc} with additivity~\cite{Iizuka:2025ioc, Iizuka:2025caq}
and local-unitary invariance to show that,
for bonds odd under local parity at both endpoints, each
contributing monomial corresponds to a closed walk on this graph
visiting every party.
On a four-site open chain, each bond must therefore be used
at least twice.
Closing the chain into a square, however, allows a single
traversal at fourth order.

In Sec.~\ref{sec:loops}, we show that this fourth-order loop
does not distinguish spins from Gaussian spin waves:
two insertions per site are insufficient to probe double occupation.
At $n=2$, the loop contributes to four-party GM for generic $a$
but cancels at $a=1/12$.
For uniform coupling $g=J/h$, the first departure from the
Gaussian identity occurs at sixth order,
\begin{equation}
 \GM_2^{(4)}(1/12)=-\frac{5}{512}g^6+\OO(g^8).
\end{equation}
By varying the bond couplings independently, we further distinguish
a retracing process that is insensitive to bond signs from a loop
process that detects the plaquette flux.

Finally, we discuss the implications of our results
in Sec.~\ref{sec:discussion}.

\section{Independent $\mathtt{q}$-party information beyond all proper groupings}
\label{sec:matched}

For a normalized $\mathtt{q}$-party pure state $\psi$, label the replicas by
$\bm r=(r_1,\ldots,r_{\mathtt{q}-1})\in\mathbb Z_n^{\mathtt{q}-1}$. Let $\bm{\delta}_j=\bm{e}_j$ for $j<\mathtt{q}$, where $\bm{e}_j$
is the $j$th unit vector, and set $\bm{\delta}_{\mathtt{q}}=\bm 0$. The replica
contraction and the multi-entropy are
\begin{equation}
 \begin{gathered}
 Z_n^{(\mathtt{q})}=\sum_{\{a_j(\bm r)\}}\prod_{\bm r}
 \psi_{a_1(\bm r)\cdots a_{\mathtt{q}}(\bm r)}\,
 \overline{\psi_{a_1(\bm r+\bm{\delta}_1)\cdots a_{\mathtt{q}}(\bm r+\bm{\delta}_{\mathtt{q}})}},
 \\
 S_n^{(\mathtt{q})}=- \frac{1}{(n-1)n^{\mathtt{q}-2}} \log Z_n^{(\mathtt{q})} .
 \end{gathered}
 \label{eq:replica}
\end{equation}
Our convention for
the cyclic replica contraction is the same as Ref.~\cite{Iizuka:2026mlw},
\begin{equation}
 \mathrm{bra}_i\longleftrightarrow\mathrm{ket}_{i+1},
 \qquad i\in\mathbb Z_n.
 \label{eq:replica-convention}
\end{equation}
{\it i.e.,} for the $\mathtt{q}$-party multi-entropy,
the bra at replica $\bm r$ is connected to the ket at replica
$\bm r+\bm{\delta}_j$ through the $j$th party.
We take the logarithm on the branch connected to $Z=1$ at a product
state. For $\mathtt{q}=2$ this gives the ordinary R\'enyi entropy.

For four parties $A,B,C,D$, we define the lower-party data as
{\small
\begin{equation}
 \begin{gathered}
 \mathcal D_{n}^{(\le3)}(\psi)=\\
 \bigl(\{S_n^{(2)}(X:X^c)\}_{\text{7 cuts}},
       \{S_n^{(3)}(XY:Z:W)\}_{\text{6 mergers}}\bigr)
 \end{gathered}
 \label{eq:lower-data}
\end{equation}}
where $X^c$ is the complement of $X$.

For pure bosonic Gaussian states (Eq.~(26) of
Ref.~\cite{Camargo:2026mtd}; see also Ref.~\cite{Camargo:2026xrd} for $\mathtt{q}=3$),
\begin{equation}
 S_{2,\rm G}^{(\mathtt{q})}=\frac{1}{2^{\mathtt{q}-2}}\sum_{X|X^c}S_{2,\rm G}(X),
 \label{eq:Gsum}
\end{equation}
where the sum counts each of the $2^{\mathtt{q}-1}-1$ nontrivial bipartitions
once. Thus the seven cuts alone fix $S_2^{(4)}$ in this class.

To rule out \emph{any} reconstruction of $S_2^{(4)}$ from
$\mathcal D_{2}^{(\le3)}$ for general pure states, it suffices
to find two states with identical lower-party data but different
four-party multi-entropies at $n=2$.
Such states, however, might still be distinguished by lower-party
entropies at $n=3$ or higher.

We establish a stronger result.
We construct a single pair of four-qubit states $\psi_+$ and $\psi_-$
satisfying
\begin{equation}
 \mathcal D_{n}^{(\le3)}(\psi_+)=\mathcal D_{n}^{(\le3)}(\psi_-),
 \qquad
 S_n^{(4)}(\psi_+)\ne S_n^{(4)}(\psi_-)
 \label{eq:matched-pair}
\end{equation}
for \emph{every} integer replica index $n\ge2$.
Moreover, this construction extends to arbitrary $\mathtt{q}\ge3$.

\subsection{A sign invisible to every proper grouping}
\label{sec:analytic-pair}

Consider $\mathtt{q}\ge3$ parties with one qubit each. Starting from the vacuum
$\ket{0^{\mathtt{q}}}$, add an amplitude $t$ for each single excitation $\ket{1_i}$
and an amplitude $\sigma t$ for the fully excited state $\ket{1^{\mathtt{q}}}$:
\begin{equation}
 \begin{gathered}
 \ket{\psi_\sigma(t)}
 =\frac{\ket{0^{\mathtt{q}}}+t\sum_{i=1}^{\mathtt{q}}\ket{1_i}+\sigma t\ket{1^{\mathtt{q}}}}
 {\sqrt{N_t}},\\ N_t=1+(\mathtt{q}+1)t^2,\qquad \sigma=\pm1 .
 \end{gathered}
 \label{eq:analytic-states}
\end{equation}
We take $0<t<1/(\mathtt{q}+1)$, independently of $n$. Which partitions can
detect the relative sign $\sigma$?

The key observation is that whether a unitary transformation
is local or nonlocal depends on how we group the qubits
into parties.

To see this explicitly, consider four qubits $A,B,C,D$.
The two states $\psi_+$ and $\psi_-$ differ only in the sign
of the amplitude of $\ket{1111}$.
Since this is the only configuration in the superposition
in which both $A$ and $B$ are in the state $\ket{1}$,
the controlled-$Z$ gate
$\mathrm{CZ}_{AB}=\operatorname{diag}(1,1,1,-1)_{AB}$
satisfies
\begin{equation}
 \mathrm{CZ}_{AB}\ket{\psi_+}=\ket{\psi_-}.
\end{equation}
For the four-party partition $A:B:C:D$, local unitary
transformations take the form
$U_A\otimes U_B\otimes U_C\otimes U_D$.
Since $\mathrm{CZ}_{AB}$ cannot be written as
$U_A\otimes U_B$, it is nonlocal with respect to this partition.

For the tripartition $AB:C:D$, however, local unitary
transformations take the form
$U_{AB}\otimes U_C\otimes U_D$.
The same controlled-$Z$ gate is now a local unitary
transformation, since it acts entirely within the party $AB$.
Consequently, no quantity invariant under local unitaries
can distinguish the two states for this tripartition.
This includes the tripartite multi-entropy as well as the
negativity across each of the three cuts $AB:CD$, $ABC:D$,
and $ABD:C$.
Relabeling covers all six tripartitions.

The same argument applies to bipartitions.
For example, for $A:BCD$, we can use $\mathrm{CZ}_{BC}$
instead of $\mathrm{CZ}_{AB}$, since both $B$ and $C$
belong to the same party $BCD$.
More explicitly, writing $\rho_X^\pm$ for the reduced states
on $X$, tracing out $BCD$ removes $\mathrm{CZ}_{BC}$ due to the cyclicity of the partial trace, so  
$\rho_A^+=\rho_A^-$.
Similarly, for $AB:CD$, tracing out $CD$ removes
$\mathrm{CZ}_{CD}$, so $\rho_{AB}^+=\rho_{AB}^-$.
Relabeling covers all seven cuts.
The R\'enyi entropies thus agree for every real $n>0$,
including the von Neumann limit $n\to 1$.

The generalization to arbitrary $\mathtt{q}$ is straightforward.
Any proper grouping $\mathcal P$ of the $\mathtt{q}$ qubits into
$\tilde{\mathtt q}$  nonempty blocks, where $2\le \tilde{\mathtt q}<\mathtt{q}$, necessarily contains at least
one block with two or more qubits.
Choosing any two qubits $i,j$ within that block, we have
$\mathrm{CZ}_{ij}\ket{\psi_+}=\ket{\psi_-}$ by the same argument.
The choice of the gate may depend on $\mathcal P$, but the
pair of states does not.
Thus, \emph{all} local-unitary invariants agree for every
proper grouping.
In the replica contraction, the gate cancels against its
adjoint, so for every integer $n\ge2$,
\begin{equation}
 S_n^{(\tilde{\mathtt q})}(\psi_-;\mathcal P)=S_n^{(\tilde{\mathtt q})}(\psi_+;\mathcal P).
 \label{eq:proper-grouping-equality}
\end{equation}

Starting from $A:B:C:D$, consider two different ways of
obtaining three parties.
If we group $A$ and $B$ together, we obtain $AB:C:D$,
for which $\mathrm{CZ}_{AB}$ is local.
If instead we trace out $D$, we obtain a mixed state on
$A:B:C$, for which $\mathrm{CZ}_{AB}$ remains nonlocal.
In the latter case, the two reduced states can indeed be
distinguished by a local-unitary invariant.\footnote{
Let $\rho_X=\rho_X^+=\rho_X^-$ for $X=A,B,C$.
The local-unitary invariant
$I_\pm=\Tr[\rho_{ABC}^\pm(\rho_A\otimes\rho_B\otimes\rho_C)]$
satisfies $I_+-I_-=4t^5/N_t^4$.
This follows from $\bra{0}\rho_X\ket{1}=t/N_t$ and the
$\ket{000}$--$\ket{111}$ coherence $\pm t^2/N_t$,
which is the only one that changes sign.
This difference alone does not certify tripartite entanglement.}

Now keep all $\mathtt{q}$ parties separate and write
$Z_\sigma=Z_n^{(\mathtt{q})}(\psi_\sigma(t))$, $R=n^{\mathtt{q}-1}$.

Let us first consider the explicit example of $\mathtt{q}=4$
and $n=2$.
Since each of the eight ket replicas admits six basis states
with nonzero amplitudes, we can evaluate the replica contraction
in Eq.~\eqref{eq:replica} directly by summing over all $6^8$
configurations. We obtain the exact expression
\begin{equation}
 Z_+-Z_-=\frac{32t^5}{N_t^8}\bigl(1+16t^2+84t^4+168t^6+106t^8\bigr).
 \label{eq:exact-four-qubit}
\end{equation}
Since all coefficients in the numerator are positive,
we immediately obtain $Z_+>Z_-$ for $t>0$.

Why does this inequality hold more generally for arbitrary
$\mathtt{q}\ge3$ and every integer $n\ge2$?
Every nonzero term in $Z_+$ is positive.
Reversing $\sigma$ changes the sign of a term if and only if
$\ket{1^{\mathtt{q}}}$ appears an odd number of times among
the kets and bras.
These terms all add in $Z_+-Z_-$.
It therefore suffices to exhibit a single such configuration.

To see how the contraction detects $\sigma$, put
$\ket{1^{\mathtt{q}}}$ at ket replica
$\bm r=\bm 0=(0,\ldots,0)$ and the vacuum
$\ket{0^{\mathtt{q}}}$ at every other ket.
Following the convention in Eq.~\eqref{eq:replica-convention},
excitation $i$ from the ket at the origin reaches the bra
satisfying $\bm r+\bm{\delta}_i=\bm 0$,
namely $\bm r=-\bm{\delta}_i$.
These $\mathtt{q}$ labels are distinct for every $n\ge2$.
Thus one fully excited ket contracts with $\mathtt{q}$
singly excited bras.
All other bras are in the vacuum.
Apart from the normalization factors, the fully excited
ket contributes $\sigma t$, while each of the $\mathtt{q}$
singly excited bras contributes $t$.
The weight of this configuration is therefore
$\sigma t^{\mathtt{q}+1}/N_t^R$.
The fully excited string can sit at any of the $R$ kets
or, with the roles interchanged, at any of the $R$ bras.
These $2R$ configurations alone give
\begin{equation}
 Z_+-Z_-\ \ge\ \frac{4Rt^{\mathtt{q}+1}}{N_t^R}>0 .
 \label{eq:star-witness}
\end{equation}
For $\mathtt{q}=4$ and $n=2$, these $2R=16$ configurations
account for the entire leading term $32t^5$ in the numerator
of Eq.~\eqref{eq:exact-four-qubit}.

To take the logarithm we also need $Z_->0$. This is easiest to see
in a different local basis. Applying a Hadamard gate $H_{\rm Had}$
at each site, we obtain the transformed wavefunction as a function
of the spin configuration $x$,
\begin{equation}
 \bra{x}H_{\rm Had}^{\otimes \mathtt{q}}\ket{\psi_\sigma(t)}
 =\frac{1+t\big(\mathtt{q}-2|x|+\sigma(-1)^{|x|}\big)}
 {\sqrt{2^{\mathtt{q}} N_t}}>0 ,
 \label{eq:hadamard-positive}
\end{equation}
where $|x|$ denotes the number of ones in the bit string $x$
({\it i.e.}, its Hamming weight).
The numerator is at least $1-(\mathtt{q}+1)t$, which is positive for $0<t<1/(\mathtt{q}+1)$. In this basis all terms in
every contraction are positive for both signs. Local unitaries leave
the contractions invariant, so the logarithms are real and continuous
from the vacuum at $t=0$.

Writing $\Delta S=S(\psi_-)-S(\psi_+)$, we obtain
\begin{equation}
 \Delta S_n^{(\mathtt{q})}
 =\frac{1}{(n-1)n^{\mathtt{q}-2}} \log(Z_+/Z_-)>0 .
 \label{eq:analytic-delta}
\end{equation}
Equations~\eqref{eq:proper-grouping-equality} and~\eqref{eq:analytic-delta}
hold for the \emph{same pair} at every integer $n\ge2$. Even the
complete set of local-unitary invariants for all proper groupings
therefore fails to determine $S_n^{(\mathtt{q})}$ at any one of these
indices.

Subtracting any fixed combination of lower-party entropies leaves
this difference unchanged. In particular, we use
\begin{align}
 \GM_n^{(3)}&=S_n^{(3)}[1:1:1]-\tfrac12S_n^{(2)}[2:1],\label{eq:GM3}\\
 \GM_n^{(4)}&=S_n^{(4)}[1:1:1:1]-\tfrac13S_n^{(3)}[2:1:1]\notag\\
 &\quad {}+aS_n^{(2)}[2:2]+\left(\tfrac13-a\right)S_n^{(2)}[3:1],\label{eq:GM4}
\end{align}
where brackets denote the sum over unordered set partitions with the
indicated block sizes, with $1,6,3,4$ terms in Eq.~\eqref{eq:GM4}. The
parameter $a$ specifies the observable and is held fixed. For every
$\mathtt{q}\ge3$, the subtraction involves only entropies of proper
groupings, so $\Delta\GM_n^{(\mathtt{q})}=\Delta S_n^{(\mathtt{q})}$ for
every choice of the subtraction parameters.

\subsection{Realization as ground states of two-body Hamiltonians}

A natural question is whether the states in
Eq.~\eqref{eq:analytic-states} can be realized as ground
states of Hamiltonians with two-body interactions.

Let us first consider the case $\mathtt{q}=4$.
The fully excited state $\ket{1111}$ differs from
every other configuration in the superposition
in at least three spins.
However, a two-body interaction can change at most
two spins at a time.
For example, for an interaction $h_{AB}$ acting only
on spins $A$ and $B$, we have
\begin{equation}
 \begin{aligned}
 \bra{1111}h_{AB}\ket{1000}
 &=\bra{11}h_{AB}\ket{10}
 \langle11|00\rangle\\
 &=0,
 \end{aligned}
\end{equation}
due to the orthogonality of the states on $C$ and $D$.
The same argument applies to any pair of spins.
Consequently, all cross terms sensitive to the relative
sign $\sigma$ vanish, and we obtain
\begin{equation}
 \bra{\psi_+}H\ket{\psi_+}
 =\bra{\psi_-}H\ket{\psi_-}
\end{equation}
for any two-body Hamiltonian $H$.

Suppose that $\ket{\psi_+}$ is a ground state of $H$
with ground-state energy $E_0$.
Then $\ket{\psi_-}$ also has energy expectation value
$E_0$ and must therefore be a ground state.
Since the two states are linearly independent for $t>0$,
the ground state must be degenerate.

More generally, for arbitrary $\mathtt{q}$, the fully
excited state differs from every other configuration
in at least $\mathtt{q}-1$ spins.
Thus, neither state can be the unique ground state
of a Hamiltonian whose terms act on at most
$\mathtt{q}-2$ spins.
In particular, for $\mathtt{q}\ge4$, neither can be
the unique ground state of a two-body Hamiltonian.

Nevertheless, both states can be realized as degenerate
ground states of a familiar spin model.
Consider the ferromagnetic spin-$1/2$ Heisenberg chain,
\begin{equation}
 H=-J\sum_{i=1}^{\mathtt{q}-1}
 \bm{S}_i\cdot\bm{S}_{i+1},
 \qquad J>0.
\end{equation}
For $J>0$, each bond attains its minimum energy
$-J/4$ in the triplet sector, which is symmetric
under the exchange of the two spins.
Since the fully polarized state $\ket{0^{\mathtt{q}}}$
simultaneously minimizes every bond energy, any ground
state must be symmetric under all nearest-neighbor
exchanges.
As these exchanges generate all permutations,
the ground-state subspace is precisely the fully
symmetric subspace with total spin
$S_{\rm tot}=\mathtt{q}/2$ and degeneracy $\mathtt{q}+1$. Both states in Eq.~\eqref{eq:analytic-states} are invariant under
permutations of the spins and therefore belong to this subspace.

Thus, for every $\mathtt{q}\ge3$ and every integer
replica index $n\ge2$, $\mathtt{q}$-party GM
distinguishes two ground states of the same
ferromagnetic Heisenberg Hamiltonian, even though
no local-unitary invariant associated with any
proper grouping of the $\mathtt{q}$ spins can
distinguish them.

\section{Closed-walk selection rule for genuine multi-entropy}
\label{sec:walks}

In the ferromagnetic Heisenberg chain, we can reverse the
relative sign in Eq.~\eqref{eq:analytic-states} without leaving
the ground-state multiplet.
 We now turn to the second question and consider bond interactions that
perturb a unique, fully polarized ground state.

We first determine which sequences of bond interactions can
contribute to GM. In Sec.~\ref{sec:loops}, we then identify
which of these contributions distinguish spins from Gaussian
spin waves.

\subsection{Hamiltonians near the polarized product state}
\label{sec:models}

Consider a finite system of sites, each with a finite-dimensional
Hilbert space. We divide the sites into $\mathtt{q}$ nonempty
parties, each of which may contain several sites. The Hamiltonian is
\begin{equation}
 H=\sum_i h_i+\sum_{\langle ij\rangle}g_{ij}V_{ij},
 \label{eq:Hgeneral}
\end{equation}
where the sum over $\langle ij\rangle$ counts each interacting
pair of sites once. The pairs can be chosen arbitrarily, and we do not
assume spatial locality. We denote the independent real couplings
$g_{ij}$ collectively by $\bm g$. Each $h_i$ has a unique ground state
$\ket{\Omega_i}$ and a gap, and the reference state is
$\ket\Omega=\bigotimes_i\ket{\Omega_i}$. We assume an onsite unitary
involution $P_i$ with
\begin{equation}
 \begin{gathered}
  P_i^2=1,\qquad [P_i,h_i]=0,\\
  P_iV_{ij}P_i=P_jV_{ij}P_j=-V_{ij},
 \end{gathered}
 \label{eq:oddodd}
\end{equation}
so that every bond is odd under the local parity at either endpoint. The
$P_i$ are not symmetries of a fixed Hamiltonian; they map one choice of
coupling signs to another. Neither $[V_{ij},V_{kl}]=0$ nor
$[h_i,V_{ij}]=0$ is required.

For spin-$1/2$ sites one can take $P_i=Z_i$, $h_i=-\omega_iZ_i$ with $\omega_i>0$, and any real combination of $XX,XY,YX,YY$ on a bond. Each of these interactions changes sign under $Z_i$ at either endpoint, so the selection rule and closed-walk bound derived below apply to all such combinations. We explain the argument using the transverse-field Ising model with bonds $X_iX_j$,
\begin{equation}
 \begin{gathered}
 \frac{H}{h}=-\sum_i Z_i+\sum_{\langle ij\rangle}g_{ij}X_iX_j,\\
  h>0,\quad g_{ij}=J_{ij}/h,
 \end{gathered}
 \label{eq:XX}
\end{equation}
on the ground-state branch connected to $\ket{0\cdots0}$. We keep the
couplings independent until we extract a coefficient. The closed-walk
bound does not apply to the full Heisenberg exchange because its $ZZ$
term is even at both endpoints.

Two properties of GM enter the argument below. First, for a product of
two layers the replica contraction factorizes,
$Z_n^{(k)}(\psi\otimes\phi)=Z_n^{(k)}(\psi)\,Z_n^{(k)}(\phi)$.
Multi-entropy and GM are therefore additive, even if a layer is trivial
on some parties. Second, GM vanishes if a whole party is a pure
spectator $\chi$. The contractions of $\chi$ give unity and leave $n$
independent copies of the remaining contraction, so
$S_n^{(k)}(\psi\otimes\chi)=S_n^{(k-1)}(\psi)$ with $S_n^{(1)}=0$, and
the subtraction in GM is constructed to cancel what
remains~\cite{Iizuka:2025caq}. 

\subsection{Local parity and the closed-walk bound}
\label{sec:selection}

\subsubsection{Which processes can contribute}

Consider the ground state of Eq.~\eqref{eq:Hgeneral} at fixed integer replica
index $n\ge2$ and fixed subtraction parameters. Near $\bm g=0$ the
gap remains open, so the ground-state projector is analytic in $\bm g$.
Each $Z$ is a polynomial in the projector entries and equals one at
$\bm g=0$, so $\log Z$ is also analytic, and we can expand
\begin{equation}
 \GM_n^{(\mathtt{q})}
 =\sum_{\{m_{ij}\}}C_{\{m_{ij}\}}
 \prod_{\langle ij\rangle}g_{ij}^{m_{ij}}.
\end{equation}
Here $m_{ij}=m_{ji}$ counts insertions of $V_{ij}$ on the bond
$\langle ij\rangle$. We ask which monomials can have nonzero coefficients.

\paragraph{A contributing process must connect all parties.}
Setting unused couplings to zero leaves a monomial's coefficient unchanged.
If its bonds form disconnected clusters, the ground state factorizes
over clusters. By additivity, GM is a sum
of terms, each depending only on the couplings in one cluster.
No monomial can mix clusters. A party untouched by these bonds remains a
pure spectator, so GM vanishes. The support must therefore be connected
and meet every party.

\paragraph{Every site must receive an even number of insertions.}
On a square with sites $1,2,3,4$ in cyclic order, take one party per
site. Conjugating Eq.~\eqref{eq:XX} by $Z_1$ reverses $g_{12}$ and
$g_{41}$ because $Z_1X_1Z_1=-X_1$. The other bonds and the field are
unchanged. The two unique ground states are related by $Z_1$ and
therefore have equal GM:
\begin{equation}
 \GM_n^{(4)}(g_{12},g_{23},g_{34},g_{41})
 =\GM_n^{(4)}(-g_{12},g_{23},g_{34},-g_{41}).
\end{equation}

Compare how two monomials transform under this sign change:
\begin{equation}
 \begin{aligned}
 g_{12}g_{23}g_{34}&\longmapsto-g_{12}g_{23}g_{34},\\
 g_{12}g_{23}g_{34}g_{41}&\longmapsto
 (-g_{12})g_{23}g_{34}(-g_{41})\\
 &\quad\ =g_{12}g_{23}g_{34}g_{41}.
 \end{aligned}
\end{equation}
In the first, site $1$ appears only once, through $g_{12}$. Its
coefficient $C$ must satisfy $C=-C$ and hence vanishes, even though the
path $1-2-3-4$ connects all four parties. In the second, site $1$
appears twice, through $g_{12}$ and $g_{41}$, and the two signs cancel. 
The same holds at every other site. This monomial supplies two insertions at each site and is therefore allowed by local parity, although its coefficient can still vanish after the GM subtraction.

By Eq.~\eqref{eq:oddodd}, conjugating $H$ by $P_i$
reverses the sign of every coupling $g_{ij}$ at site $i$
and leaves all other couplings unchanged.
A monomial thus acquires the sign $(-1)^{\sum_{j\ne i}m_{ij}}$,
where the sum runs over the sites $j$ coupled to $i$.
Since GM is invariant under this local unitary, a nonzero
coefficient requires that
\begin{equation}
 \sum_{j\ne i}m_{ij}\ \text{is even for every site }i.
 \label{eq:even}
\end{equation}
Thus the total number of insertions at each site must be even; the number of uses of an individual bond need not be even. The square illustrates this distinction: each bond is used once, while each site receives two insertions.

\subsubsection{Odd bonds give closed walks}

For a monomial contributing to GM, draw $m_{ij}$ copies of each bond
$\langle ij\rangle$ and omit isolated sites. The resulting multigraph
is connected, meets every party and has even degree at each vertex.
It admits an Euler circuit, a closed walk on the interaction graph
using each bond $\langle ij\rangle$ exactly $m_{ij}$ times.
The walk records multiplicities, not the time order of the insertions.
Its length is the degree of the monomial. The same connectedness and local parity arguments apply to the ordinary multi-entropy $S_n^{(\mathtt{q})}$, so its contributing monomials also correspond to closed walks. For GM, the cancellation of pure spectators imposes the additional requirement that each such walk visit every party. For example, if only $g_{12}$ is nonzero on the square, $S_2^{(4)}=g_{12}^2/8+\OO(g_{12}^4)$, whereas $\GM_2^{(4)}=0$ because parties $3$ and $4$ are pure spectators.

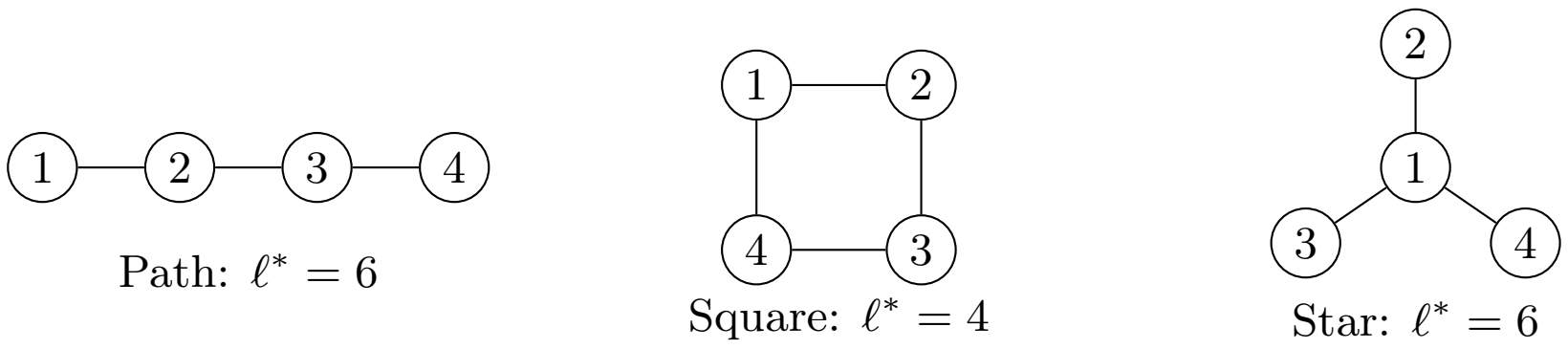
\begin{figure*}[t]
\centering
\begin{tikzpicture}[scale=0.95,every node/.style={font=\small},site/.style={circle,draw,fill=white,inner sep=2.2pt}]
 \begin{scope}
  \node[site](a) at (0,0){1};\node[site](b) at (1,0){2};
  \node[site](c) at (2,0){3};\node[site](d) at (3,0){4};
  \draw(a)--(b)--(c)--(d);
  \node at (1.5,-0.75){Path: $\ell^*=6$};
 \end{scope}
 \begin{scope}[xshift=5.2cm]
  \node[site](a) at (0,0.6){1};\node[site](b) at (1.2,0.6){2};
  \node[site](c) at (1.2,-0.6){3};\node[site](d) at (0,-0.6){4};
  \draw(a)--(b)--(c)--(d)--(a);
  \node at (0.6,-1.1){Square: $\ell^*=4$};
 \end{scope}
 \begin{scope}[xshift=10cm]
  \node[site](a) at (0,0){1};\node[site](b) at (0,0.9){2};
  \node[site](c) at (-0.8,-0.55){3};\node[site](d) at (0.8,-0.55){4};
  \draw(a)--(b);\draw(a)--(c);\draw(a)--(d);
  \node at (0,-1.1){Star: $\ell^*=6$};
 \end{scope}
\end{tikzpicture}
\caption{Interaction graphs with one party per site and their shortest
closed walks visiting all parties.}
\label{fig:graphs}
\end{figure*}

Let $\ell^*$ be the length of the shortest closed walk
visiting every party. We take $g_{ij}=\OO(g)$ for all bonds
as $g\to0$. We therefore obtain the following lower bound on
the perturbative order at which GM can first appear:
\begin{equation}
 \GM_n^{(\mathtt{q})}=\OO(g^{\ell^*}).
 \label{eq:bound}
\end{equation}
If no such walk exists, GM vanishes near the origin.
On a tree, every crossed bond must be crossed back, so $\ell^*$ is twice
the number of bonds of the smallest subtree meeting all parties. A simple
cycle meeting all parties can instead be traversed once. With one party per
site, the leading allowed monomials of the four-site path, square and star
are $g_{12}^2g_{23}^2g_{34}^2$, $g_{12}g_{23}g_{34}g_{41}$ and
$g_{12}^2g_{13}^2g_{14}^2$, so $\ell^*=6,4,6$ (Fig.~\ref{fig:graphs}).

The walks are $1\to2\to3\to4\to1$ on the square and $1\to2\to3\to4\to3\to2\to1$ on the path. A closed walk can retrace bonds, so the graph need not contain a cycle.

An allowed walk need not survive. A triangle with three single-site parties has $\ell^*=3$, yet the coefficient of $g_{12}g_{23}g_{31}$ in $\GM_2^{(3)}$ vanishes, as shown in Sec.~\ref{sec:checks}.

\section{Gaussian loops and their breakdown}
\label{sec:loops}

In this section, we study the transverse-field Ising model
in Eq.~\eqref{eq:XX} on a square. Our goal is to show how closed
walks contribute to GM and how the Gaussian identity
$\GM_2^{(4)}(1/12)=0$ breaks down.

\subsection{Perturbative calculation on a square}
\label{sec:loop}

Consider the four-site square shown in the middle panel
of Fig.~\ref{fig:graphs}, with one party per site.
We label the four sites cyclically by $1,2,3,4$.
Only neighboring spins interact, with four independent
couplings $g_{12},g_{23},g_{34}$ and $g_{41}$.
There are no interactions along the diagonals,
{\it i.e.}, $g_{13}=g_{24}=0$.
The Hamiltonian is
\begin{equation}
 \begin{aligned}
 \frac{H}{h}&=H_0+V,\\
 H_0&=-Z_1-Z_2-Z_3-Z_4,\\
 V&=g_{12}X_1X_2+g_{23}X_2X_3\\
  &\quad+g_{34}X_3X_4+g_{41}X_4X_1.
 \end{aligned}
\end{equation}

By the closed-walk bound, the only possible fourth-order
term in four-party GM is proportional to
$g_{12}g_{23}g_{34}g_{41}$.
We keep the four couplings independent through sixth order.
This will allow us to distinguish a process that goes around
the square from one that retraces three of its bonds.
We set $n=2$.

\subsubsection{Ground-state perturbation theory}

We expand the ground state as
$\ket{\Phi}=\ket{0000}+\sum_{m\ge1}\ket{\Phi^{(m)}}$ and its energy as
$E/h=-4+\sum_{m\ge1}E^{(m)}$, where $m$ is the order in the couplings.
We normalize $\langle0000|\Phi\rangle=1$. A state $\ket{x}$ with $|x|$
flipped spins has unperturbed energy $-4+2|x|$, so for $x\ne0000$ the
Schr\"odinger equation gives
\begin{align}
 E^{(m)}&=\bra{0000}V\ket{\Phi^{(m-1)}},\label{eq:sq-energy-rec}\\
 \langle x|\Phi^{(m)}\rangle
 &=-\frac{1}{2|x|}\biggl[
 \bra{x}V\ket{\Phi^{(m-1)}}\notag\\
 &\qquad{}-\sum_{s=1}^{m-1}E^{(s)}
 \langle x|\Phi^{(m-s)}\rangle\biggr],
 \label{eq:sq-state-rec}
\end{align}
with $\ket{\Phi^{(0)}}=\ket{0000}$. The first two orders are
\begin{equation}
 \begin{aligned}
 \ket{\Phi^{(1)}}={}&-\frac14\bigl(
 g_{12}\ket{1100}+g_{23}\ket{0110}\\
 &\quad+g_{34}\ket{0011}+g_{41}\ket{1001}\bigr),\\
 \ket{\Phi^{(2)}}={}&
 \frac18(g_{12}g_{23}+g_{34}g_{41})\ket{1010}\\
 &+\frac18(g_{23}g_{34}+g_{41}g_{12})\ket{0101}\\
 &+\frac1{16}(g_{12}g_{34}+g_{23}g_{41})\ket{1111}.
 \end{aligned}
\end{equation}
Since $V$ flips two spins at a time, only the eight basis
states with an even number of flipped spins are needed.

\subsubsection{Direct evaluation of multi-entropy and GM}
\label{sec:checks}

We now normalize the wavefunction,
\begin{equation}
 \ket{\psi}=\frac{\ket{\Phi}}{\sqrt{N}},\qquad
 N=\langle\Phi|\Phi\rangle=\sum_x|\langle x|\Phi\rangle|^2,
\end{equation}
and substitute its amplitudes directly into
Eq.~\eqref{eq:replica}. For each partition $\mathcal P$ into
$\tilde{\mathtt q}$ blocks, we group the spin indices in each block into one
index. There are $R=2^{\tilde{\mathtt q}-1}$ kets and $R$ bras. Equivalently,
if $Z_{\mathcal P}$ denotes the contraction of the
\emph{unnormalized} amplitudes, we obtain
\begin{equation}
 S_2(\mathcal P)=-\frac{1}{2^{\tilde{\mathtt q}-2}} \left( \log Z_{\mathcal P}-R\log N \right).
 \label{eq:square-normalization}
\end{equation}
In both $N$ and $Z_{\mathcal P}$, a flipped spin in a ket
must be matched by a flipped spin in a bra. Thus every term
other than the vacuum contains at least two nonvacuum
amplitudes. With $\langle0000|\Phi\rangle=1$, it suffices
to compute $\ket{\Phi^{(m)}}$ through $m=5$ to obtain all
entropies through sixth order.

For example, with all four spins separate, there are eight
ket replicas. For each choice of their spin configurations
we read off the eight bra configurations using
Eq.~\eqref{eq:replica-convention}. We multiply the sixteen
amplitudes, discard terms of degree higher than six, and
sum over the ket configurations. For the uniform square,
$g_{12}=g_{23}=g_{34}=g_{41}=g$, this gives
\begin{align}
 N&=1+\frac{g^2}{4}+\frac{21g^4}{64}
 +\frac{7g^6}{256}+\OO(g^8),\label{eq:square-norm}\\
 Z_{1:2:3:4}&=1+\frac{g^4}{16}+\frac{3g^6}{32}+\OO(g^8).
\end{align}
Substituting into Eq.~\eqref{eq:square-normalization} gives
\begin{equation}
 \begin{aligned}
 S_2^{(4)}&=2\log N-\tfrac14\log Z_{1:2:3:4}\\
 &=\frac{g^2}{2}+\frac{37g^4}{64}-\frac{47g^6}{384}+\OO(g^8).
 \end{aligned}
\end{equation}

We repeat the contraction for the six tripartitions and
seven bipartitions, keeping all four couplings independent
until after the logarithms have been expanded.
Table~\ref{tab:sq-direct} gives the resulting entropy
sums and the value of GM at $a=1/12$.\footnote{The
same calculation on the triangle at the end of
Sec.~\ref{sec:selection} gives the coefficient $-3/8$ of
$g_{12}g_{23}g_{31}$ in $S_2^{(3)}$ and $-1/4$ in each
bipartite entropy. They cancel in Eq.~\eqref{eq:GM3}:
$-3/8-\tfrac12(3)(-1/4)=0$.}

\begin{table*}[t]
\caption{Coefficients obtained by direct replica contraction at $n=2$.
For independent couplings we list the coefficient of each indicated
monomial, without summing over rotations. For the uniform square and
open path we give the full coefficients after setting
$(g_{12},g_{23},g_{34},g_{41})$ to $(g,g,g,g)$ and $(g,g,g,0)$, respectively.
The last row follows from Eq.~\eqref{eq:GM4}.}
\label{tab:sq-direct}
\centering
\small
\setlength{\tabcolsep}{5pt}
\renewcommand{\arraystretch}{1.16}
\begin{tabular}{@{}lrrr@{\qquad}rrr@{\qquad}rrr@{}}
\toprule
&\multicolumn{3}{c}{Independent couplings}
&\multicolumn{3}{c}{Uniform square}
&\multicolumn{3}{c}{Open path}\\
\cmidrule(lr){2-4}\cmidrule(lr){5-7}\cmidrule(l){8-10}
& $g_{12}g_{23}g_{34}g_{41}$ & $g_{12}^2g_{23}^2g_{34}^2$ & $g_{12}^3g_{23}g_{34}g_{41}$
& $g^2$ & $g^4$ & $g^6$ & $g^2$ & $g^4$ & $g^6$\\
\midrule
$S_2^{(4)}[1:1:1:1]$ & $29/64$ & $39/1024$ & $-47/1024$
 & $1/2$ & $37/64$ & $-47/384$ & $3/8$ & $5/128$ & $-3/1024$\\
$S_2^{(3)}[2:1:1]$ & $73/32$ & $23/128$ & $-69/256$
 & $5/2$ & $91/32$ & $-161/192$ & $15/8$ & $21/128$ & $-19/512$\\
$S_2^{(2)}[2:2]$ & $7/8$ & $3/64$ & $-35/256$
 & $1$ & $17/16$ & $-217/384$ & $3/4$ & $3/64$ & $-3/64$\\
$S_2^{(2)}[3:1]$ & $15/16$ & $35/512$ & $-35/256$
 & $1$ & $9/8$ & $-23/48$ & $3/4$ & $3/64$ & $-13/512$\\
\midrule
$\GM_2^{(4)}(1/12)$ & $0$ & $-5/6144$ & $-5/3072$
 & $0$ & $0$ & $-5/512$ & $0$ & $0$ & $-5/6144$\\
\bottomrule
\end{tabular}
\end{table*}

For example, the coefficient of $g_{12}g_{23}g_{34}g_{41}$
in $S_2^{(4)}$ is $29/64$, whereas the coefficient of $g^4$
on the uniform square is $37/64$. The latter includes terms
with repeated bonds. At fourth order, all such terms cancel
in GM by Sec.~\ref{sec:selection}. Substituting the first
column of Table~\ref{tab:sq-direct} into Eq.~\eqref{eq:GM4},
we find that the coefficient of $g_{12}g_{23}g_{34}g_{41}$
in $\GM_2^{(4)}(a)$ is
\begin{equation}
 \frac1{64}\left[29-\frac{146}{3}+56a
 +60\left(\frac13-a\right)\right]=\frac{1-12a}{192}.
 \label{eq:square}
\end{equation}
At sixth order, the same subtraction gives $(1-22a)/1024$
for $g_{12}^2g_{23}^2g_{34}^2$ and $-5/3072$ for
$g_{12}^3g_{23}g_{34}g_{41}$. We will see in
Sec.~\ref{sec:sixth-walks} why these two monomials and
their rotations exhaust the possibilities.

For uniform couplings $g=J/h$, the four rotations of each
sixth-order monomial contribute equally. We obtain
\begin{equation}
 \GM_{2}^{(4)}(a)=\frac{1-12a}{192}g^4
 -\frac{1+33a}{384}g^6+\OO(g^8).\label{eq:sqGM}
\end{equation}
In particular, at $a=1/12$ the fourth-order term vanishes,
leaving
\begin{equation}
 \GM_{2}^{(4)}(1/12)=-\frac5{512}g^6+\OO(g^8).
 \label{eq:square-special}
\end{equation}
We also evaluated GM by exact diagonalization for uniform and
nonuniform couplings and found agreement with these coefficients. We next show that the Gaussian spin-wave approximation reproduces the fourth-order contribution to GM exactly. Its cancellation at $a=1/12$ then follows from the Gaussian identity derived in Ref.~\cite{Camargo:2026mtd}.

\subsection{Why the fourth-order loop is Gaussian}
\label{sec:gaussian}

To understand this cancellation, compare the four spins with
the linear spin-wave reference~\cite{Holstein:1940zp}. We keep
the field and all four couplings fixed and replace the spin
flips by canonical bosons. On the square,
the resulting Hamiltonian is
\begin{equation}
 \frac{H_{\rm G}}h=-4+2\sum_ia_i^\dagger a_i
 +\sum_{\langle ij\rangle}g_{ij}(a_i+a_i^\dagger)(a_j+a_j^\dagger).
 \label{eq:HG}
\end{equation}
Unlike a spin-$1/2$ site, a bosonic site allows multiple occupation.
Identifying spin up and down with occupations $0$ and $1$, the spin
Hamiltonian~\eqref{eq:XX} is the compression of $H_{\rm G}$ to at most one
boson per site.

Setting $a_i=(x_i+i\pi_i)/\sqrt2$, we obtain
\begin{equation}
 \frac{H_{\rm G}}h=\bm{\pi}^T\bm{\pi}+\bm x^T(I+G)\bm x-8,
\end{equation}
where $G_{ij}=g_{ij}$ on bonds and zero otherwise. Since $H_{\rm G}$ is
quadratic, its ground state is a pure bosonic Gaussian state for
$I+G>0$, which holds for sufficiently small couplings.

Consider a single traversal of the square, for example,
\begin{equation}
\ket{0000}
\xrightarrow{12}\ket{1100}
\xrightarrow{23}\ket{1010}
\xrightarrow{34}\ket{1001}
\xrightarrow{41}\ket{0000}.
\end{equation}
This process consists of pair creation, two successive hops, and pair annihilation. Since no site is doubly occupied, the hard-core constraint plays no role.

More generally, in the term proportional to $g_{12}g_{23}g_{34}g_{41}$, each site receives exactly two insertions across all ket and bra replicas. At a given site, follow a ket from the vacuum to the contraction and the paired bra back to the vacuum. Reaching double occupation along this sequence would require at least four insertions, $0\to1\to2\to1\to0$. Thus only occupations $0$ and $1$ occur, for which the spin and bosonic matrix elements and excitation energies coincide.

Every nonempty proper subset of the four bonds has a vertex of odd degree. Local parity therefore excludes both energy corrections in Eq.~\eqref{eq:sq-state-rec} and products of lower-order terms in the logarithms in Eq.~\eqref{eq:square-normalization} from this monomial. The same argument applies to bosons with $(-1)^{a_i^\dagger a_i}$ in place of $Z_i$. Hence the coefficient of $g_{12}g_{23}g_{34}g_{41}$ is identical in the two models for every partition $\mathcal P$, and therefore also for GM. The same argument applies to a single traversal of any simple cycle: each site again receives two insertions, and every nonempty proper subset of the bonds has a vertex of odd degree.

For the tripartite information $I_3^{(2)}=S_2^{(2)}[3:1]-S_2^{(2)}[2:2]$, the first column of Table~\ref{tab:sq-direct} gives $15/16-7/8=1/16$ for the coefficient of $g_{12}g_{23}g_{34}g_{41}$. The Gaussian identity~\eqref{eq:reconstruction1} therefore predicts the corresponding coefficient in $\GM_2^{(4)}(a)$ to be
\begin{equation}
 \frac1{16}\left(\frac1{12}-a\right)=\frac{1-12a}{192},
\end{equation}
in agreement with Eq.~\eqref{eq:square}. At $a=1/12$, the entire fourth-order contribution vanishes.

\subsection{Origin of the sixth-order contribution}
\label{sec:sixth-walks}
\label{sec:residual}

\subsubsection{When the hard-core constraint matters}

As shown in Sec.~\ref{sec:gaussian}, a closed walk can probe the hard-core constraint only if
\begin{equation}
 \sum_{j\ne i}m_{ij}\ge4\qquad\text{at some site}.
 \label{eq:d4}
\end{equation}
On the square, the shortest closed walks satisfying this condition and visiting all four sites have length six. For example, the bosonic model allows
\begin{equation}
\begin{aligned}
\ket{0000}
&\xrightarrow{12}\ket{1100}
\xrightarrow{23}\ket{1\mathbf{2}10}
\xrightarrow{34}\ket{1\mathbf{2}01}\\
&\xrightarrow{12}\ket{0101}
\xrightarrow{23}\ket{0011}
\xrightarrow{34}\ket{0000}.
\end{aligned}
\end{equation}
Here site $2$ becomes doubly occupied, which is forbidden in the spin
model. The bond multiplicities are
$(m_{12},m_{23},m_{34},m_{41})=(2,2,2,0)$, corresponding to a path
along which every bond is used twice.

\subsubsection{Retracing and flux-sensitive walks}

Let us label a walk on the square by its bond multiplicities
$(m_{12},m_{23},m_{34},m_{41})$. By Eq.~\eqref{eq:even}, the four
multiplicities are either all even or all odd. At sixth order, only
two types of walk visit all four sites, up to rotations. The first,
$(2,2,2,0)$, retraces the path $1-2-3-4$. It does not use bond $41$,
but still visits every site, with four insertions at each of the
interior sites $2$ and $3$. The second, $(3,1,1,1)$, goes around the
square and uses bond $12$ three times, with four insertions at each
of the sites $1$ and $2$. Both satisfy Eq.~\eqref{eq:d4}.

The two sixth-order coefficients in the last row of
Table~\ref{tab:sq-direct} therefore give the full result:
\begin{equation}
 \begin{aligned}
 \GM_2^{(4)}(1/12)={}&-\frac5{6144}\bigl(
 g_{12}^2g_{23}^2g_{34}^2+g_{23}^2g_{34}^2g_{41}^2\\
 &\qquad{}+g_{34}^2g_{41}^2g_{12}^2+g_{41}^2g_{12}^2g_{23}^2\bigr)\\
 &-\frac5{3072}\,g_{12}g_{23}g_{34}g_{41}\\
 &\qquad{}\times\bigl(g_{12}^2+g_{23}^2+g_{34}^2+g_{41}^2\bigr)
 +\OO(g^8).
 \end{aligned}
 \label{eq:gm-bonds}
\end{equation}
Setting $g_{41}=0$ and the remaining couplings to $g$ leaves only the
doubled path $1\to2\to3\to4\to3\to2\to1$, giving $-5g^6/6144$. For
uniform couplings, the four rotations of each process give
$4(-5/6144-5/3072) g^6 =-5 g^6/512$, recovering Eq.~\eqref{eq:square-special}.

The two processes respond differently to the signs of the couplings.
The first term in Eq.~\eqref{eq:gm-bonds} is insensitive to bond signs
because every bond in the doubled path is used twice. The second term depends on the bond signs only through
$f_C=\operatorname{sgn}(g_{12}g_{23}g_{34}g_{41})$, which we call the
plaquette flux. In the $Z$ basis, $g_{ij}$ is the matrix element of
$H/h$ for flipping spins $i$ and $j$. As in Sec.~\ref{sec:selection},
conjugation by $Z_i$ reverses the signs of the two couplings incident
on site $i$. Since the signs change in pairs, $f_C$ is invariant.
For $f_C=+1$, we can make all four couplings have the same sign by
successive conjugations. For $f_C=-1$, one coupling always differs
in sign from the other three. We can move this sign difference around
the square but cannot eliminate it. In this case, the square is
frustrated. When all four bonds have the same magnitude $g>0$, we find
\begin{equation}
 \begin{aligned}
 &\GM_2^{(4)}(1/12)=-\frac5{1536}(1+2f_C)g^6+\OO(g^8)\\
 &\quad=\begin{cases}
 -\tfrac{5}{512}\,g^6+\OO(g^8), & f_C=+1\,\text{(unfrustrated)},\\[4pt]
 +\tfrac{5}{1536}\,g^6+\OO(g^8), & f_C=-1\,\text{(frustrated)}.
 \end{cases}
 \end{aligned}
 \label{eq:gm-flux}
\end{equation}
Frustration thus reverses the sign of the sixth-order contribution for
equal bond magnitudes. For unequal magnitudes, Eq.~\eqref{eq:gm-bonds}
shows that a frustrated square gives a positive sixth-order
contribution precisely when
\begin{equation}
 \begin{aligned}
 &2\bigl(g_{12}^2+g_{23}^2+g_{34}^2+g_{41}^2\bigr)\\
 &\quad>|g_{12}g_{23}g_{34}g_{41}|
 \left(\frac1{g_{12}^2}+\frac1{g_{23}^2}
 +\frac1{g_{34}^2}+\frac1{g_{41}^2}\right).
 \end{aligned}
 \label{eq:gm-sign-condition}
\end{equation}
At equality, the sixth-order contribution vanishes. As one bond
weakens, the flux contribution vanishes linearly in that coupling,
whereas the remaining doubled path gives a finite negative
contribution. A frustrated square can therefore have negative
$\GM_2^{(4)}(1/12)$.

\section{Discussion}
\label{sec:discussion}

Two signs appear in this paper, and they play different roles. The
first is the relative sign $\sigma$ in Eq.~\eqref{eq:analytic-states},
which distinguishes two ground states of the ferromagnetic Heisenberg
chain. It is invisible to every proper grouping, but
$\GM_2^{(4)}(1/12)$ detects it for $\mathtt{q}=4$. The second is the
plaquette flux $f_C$ of the transverse-field Ising model on a square.
It is already visible at fourth order in $I_3^{(2)}$, a combination of
bipartite entropies. $\GM_2^{(4)}(1/12)$ cancels this leading flux
contribution and first becomes sensitive to frustration through a
closed walk that traverses one bond three times and probes the
hard-core constraint at both ends of that bond.

The spin expansion concerns finite systems near the polarized state. A thermodynamic limit requires control of cluster proliferation. Our explicit spin coefficients are for $n=2$. It remains open whether lower-party data at all integer replica indices determine $S_n^{(4)}$ for every nondegenerate ground state of the transverse-field Ising model.

\begin{acknowledgments}
The author thanks Hugo A. Camargo and Mitsuhiro Nishida for helpful comments on the manuscript.
N.I.~was supported in part by NSTC of Taiwan Grant Number 114-2112-M-007-025-MY3, and by MEXT KAKENHI Grant-in-Aid for Transformative Research Areas A ``Extreme Universe'' No.~21H05184. The author used 
GPT-6.2 and 6.3 Astra (OpenAI) and Claude Opus 5.6 and Sonnet 5.6 (Anthropic) to assist with the development and examination of mathematical arguments, numerical computations, and manuscript preparation. All results were checked by the author, who takes full responsibility for the content of this paper.
\end{acknowledgments}

\bibliographystyle{apsrev4-2}
\bibliography{refs}
\end{document}